%% file: layered_astar_n4.tex
\documentclass[3p]{elsarticle}
\makeatletter
\def\ps@pprintTitle{\let\@oddhead\@empty\let\@evenhead\@empty
  \def\@oddfoot{\reset@font\hfil\thepage\hfil}\let\@evenfoot\@oddfoot}
\makeatother
\usepackage{amsmath,amssymb,amsthm}
\usepackage{graphicx}
\usepackage{textcomp}
\usepackage{booktabs}
\usepackage{array}
\usepackage{tabularx}
\usepackage{algorithm}
\usepackage{algpseudocode}
\usepackage{placeins}
\usepackage{hyperref}

\newtheorem{theorem}{Theorem}
\newtheorem{lemma}[theorem]{Lemma}

\theoremstyle{definition}

\theoremstyle{remark}

\newcommand{\F}{\mathbb{F}_2}
\newcommand{\QC}{\operatorname{QC}}
\newcommand{\NOT}{\mathrm{NOT}}
\newcommand{\CNOT}{\mathrm{CNOT}}
\newcommand{\Per}{\mathrm{Per}}
\newcommand{\Toff}{\mathrm{T}}
\newcommand{\id}{\mathrm{id}}

\newcommand{\Lib}{\mathcal{L}}
\newcommand{\Circ}{\mathcal{C}}

\newcommand{\AuthorEmail}{krzysztof.podlaski@uni.lodz.pl}
\newcommand{\AuthorORCID}{0000-0002-2883-0773}

\begin{document}
\begin{frontmatter}

\title{Certified Quantum-Cost-Optimal Synthesis of 4-Bit Reversible Circuits with Layered A*}

\author{Krzysztof Podlaski\corref{cor1}}
\ead{\AuthorEmail}
\cortext[cor1]{Corresponding author. ORCID: \AuthorORCID.}
\affiliation{organization={Department of Intelligent Systems, Faculty of Physics and Applied Informatics, University of Lodz},
  city={\L{}\'od\'z},
  country={Poland}}

\begin{abstract}
Reversible circuits are a candidate technology for energy-efficient computing and an essential part of quantum
computing, where every classical subroutine of a quantum algorithm must be implemented reversibly. For quantum
implementations one of the relevant measures of a circuit is quantum cost, the number of elementary quantum gates it requires. Existing synthesis methods find circuits for four-bit reversible functions, but do not assess their optimality. We compute the exact minimum quantum cost of four-bit reversible functions
in a library of NOT, controlled-NOT, Toffoli and Peres gates and certify it. For every function we give an optimal circuit and a proof that no cheaper circuit exists. We formulate synthesis as a shortest-path problem among all permutations of sixteen rows and solve it with Layered A*, a variant of A* search that expands whole buckets of states of equal priority in parallel. We design admissible lower bounds for the quantum cost: a two-column pattern database, an exact perimeter around the identity, and a parity bound for odd functions. We check both parts of every result, the optimal circuit (upper bound) and the proof that no cheaper circuit exists (lower bound), independently. A simulation checks each circuit, and an independent reconstruction checks the tables behind the lower bounds. We certify the optimum of fifty-six benchmark functions. For most of them an earlier method had found optimal circuits without being able to prove their optimality. For eleven functions the optimum is lower than the best published value.
\end{abstract}


\end{frontmatter}

\section{Introduction}\label{sec:intro}

The energy consumed by computation is a growing concern, and reducing it is part of the plans for
environmentally sustainable technology. Reversible computing is one of the candidate directions
\cite{Frank2017,DeBenedictis2017,Conte2017,Hayashi2017}, since a computation that loses no information avoids the energy
dissipation that, by Landauer's principle, accompanies the erasure of information in conventional circuits
\cite{Landauer1961,Bennett1973}. Reversible circuits, which realize bijective Boolean functions, are moreover an
essential part of quantum computing, where every classical subroutine of a quantum algorithm, such as an oracle, must be
implemented reversibly \cite{Nielsen2010}. Synthesis, the construction of a circuit
for a given reversible function, has been approached by transformation-based, cycle-based, BDD-based, template-based and
evolutionary methods \cite{miller2003,Saeedi2010,Wille2010,Maslov2005,Wang2015} (see \cite{Saeedi2013} for a survey).
These methods produce circuits, but they do not tell how far a circuit is from the best possible one.

For a quantum computer one of the relevant measures is the quantum cost, i.e., the number of elementary quantum gates needed to
implement a circuit \cite{Barenco1995}. In this measure the gate library matters. For example, a Peres gate has cost $4$, whereas it is equivalent to a Toffoli gate followed by a $\CNOT$ gate, which together cost $5+1$ \cite{Maslov2003}, so a library with Peres gates allows one to build cheaper
circuits, and its optimal circuits differ from those of a library of Toffoli gates only. Optimal circuits are known in
two related settings, namely for small functions in a library of elementary quantum gates, found by symbolic reachability
analysis \cite{Hung2006}, and for all $4$-bit functions with respect to the gate count \cite{Golubitsky2010}. For the quantum cost of $4$-bit functions, the published values are costs of
particular circuits, obtained by heuristic search \cite{Wang2015}, by an exhaustive search restricted to a window of
gate counts \cite{Szyprowski2011}, or by cascading a database of optimal circuits of up to eight gates
\cite{Li2014}. The last method uses the same gate library as this paper and finds circuits of very low cost, but only
its circuits of up to eight gates are guaranteed to be optimal, and the others are, in the words of its authors,
near-optimal. All these values are upper bounds on the optimum.

In this paper we compute the exact minimum quantum cost of $4$-bit reversible functions in the library of $\NOT$,
$\CNOT$, Toffoli and Peres gates, and we certify it. For every function we give a circuit and a proof that no
cheaper circuit exists. The problem is a shortest-path problem in a graph with $16!\approx 2.1\cdot 10^{13}$ vertices,
and we solve it with A* search \cite{Hart1968}. Three ingredients make the search fast enough:
\begin{itemize}
  \item admissible lower bounds tailored to the quantum cost;
  \item omitting the most expensive gates where they are unnecessary;
  \item Layered A*, a variant of A* that expands whole buckets of states of equal priority at once, with batched,
        parallel evaluation of the heuristic.
\end{itemize}
Because the result is a claim of optimality, we check it from both sides. An independent program simulates every circuit, and we rebuild and test the tables behind the lower bounds independently (Section~\ref{sec:verification}).

We certify the optimum of $56$ benchmark functions from the literature. Li et al.~\cite{Li2014} had already found almost all optimal circuits of the functions they consider, but could not prove their optimality. For two of these functions the optimum is lower than the published value. For nine further
functions, whose best published circuits were optimized without Peres gates \cite{Wang2015}, the optimum is lower by
up to $8$. Every function is certified on a single workstation in less than a minute.

The paper is organized as follows. Section~\ref{sec:prelim} introduces reversible functions, the gate library, the
quantum cost and the formulation of synthesis as a shortest-path problem. Section~\ref{sec:bounds} describes the lower
bounds used as the heuristic, and Section~\ref{sec:layered} the Layered A* algorithm. Section~\ref{sec:verification}
explains how we verified the results, Section~\ref{sec:results} presents them, and Section~\ref{sec:conclusions}
concludes. To keep the main text readable, we collect the formal arguments, i.e.,\ the proofs that the lower bounds are admissible and that Layered A* returns an optimal circuit, in Appendix~\ref{app:proofs}. Appendix~\ref{app:functions}
gives the explicit results, i.e., the truth table of every benchmark function, which fixes its definition unambiguously, and
a certified optimal circuit of each function, so that every reported cost can be checked by hand.

\section{Reversible logic}\label{sec:prelim}

\subsection{Reversible functions and the gate library}\label{sec:prelim:library}

Let $\F=\{0,1\}$ be the two-element field, with addition $\oplus$ (XOR) and multiplication $\wedge$ (AND). An
\emph{$n\times n$ reversible function} is a bijection $\pi:\F^n\to\F^n$. Throughout the paper $n=4$, and a
\emph{reversible function} means a $4\times 4$ reversible function. We identify a vector $x=(x_1,\dots,x_4)\in\F^4$ of
signals on the four lines with the number $x=\sum_{j=1}^{4}x_j2^{\,4-j}\in\{0,\dots,15\}$, where line~$1$ carries the most
significant bit. The \emph{truth table} of a reversible function $\pi$ is the vector $[\pi(0),\pi(1),\dots,\pi(15)]$.
Its index $x$ is called a \emph{row}, and $\pi(x)$ is the output in row~$x$. Since $\pi$ is bijective, the entries of
its truth table are the numbers $0,\dots,15$, each exactly once. A reversible function is therefore the same object as a
permutation of the $16$ rows, and we use both terms. The identity function is $\id:=[0,1,\dots,15]$. For reversible
functions $\pi$ and $\rho$ we write $\pi\rho:=\pi\circ\rho$, so that $(\pi\rho)(x)=\pi(\rho(x))$ and $\rho$ acts first.

The gates are of two kinds. A \emph{Toffoli gate} $\Toff_k(l_1,\dots,l_{k-1};t)$, $1\le k\le 4$, has $k-1$ pairwise
distinct \emph{control lines} $l_1,\dots,l_{k-1}$ and a \emph{target line} $t$ different from them. It inverts the bit on
the target line when all control lines carry $1$:
\begin{equation}\label{eq:toff_gate}
  y_j := x_j \quad (j\ne t), \qquad
  y_t := x_t \oplus (x_{l_1}\wedge\cdots\wedge x_{l_{k-1}}),
\end{equation}
where the empty conjunction ($k=1$) equals $1$. The index $k$ is the number of lines the gate acts on, the order of the
control lines does not matter, and every Toffoli gate is self-inverse. We write $\NOT(t):=\Toff_1(\,;t)$ and
$\CNOT(l_1;t):=\Toff_2(l_1;t)$. A \emph{Peres gate} $\Per(l_1,l_2;t)$ on three distinct lines replaces $x_t$ by
$x_t\oplus(x_{l_1}\wedge x_{l_2})$ and $x_{l_2}$ by $x_{l_1}\oplus x_{l_2}$ and leaves all other bits unchanged
\cite{Peres1985,Szyprowski2011}. Its inverse is denoted by $\Per^{-1}(l_1,l_2;t)$. The lines $l_1$ and $l_2$ play different
roles (the bit on $l_2$ is changed, the bit on $l_1$ is not), so $\Per(l_1,l_2;t)$ and $\Per(l_2,l_1;t)$ are different
gates.

The \emph{gate library} $\Lib$ consists of all these gates on four lines, $80$ in total (Table~\ref{tab:qcosts}). For a
library gate $g$, let $\pi_g$ denote the reversible function it realizes. A \emph{circuit} is a finite sequence
$\Circ=(g_1,\dots,g_m)$ of library gates, $g_1$ applied first. It \emph{realizes} the reversible function
$\pi_{\Circ}:=\pi_{g_m}\cdots\pi_{g_1}$ (the empty circuit realizes $\id$), and a circuit with $\pi_{\Circ}=\pi$ is a
\emph{circuit of $\pi$}. Every reversible $4\times 4$ function has a circuit built only from Toffoli-type and Peres gates, without using additional
lines \cite{Toffoli1980,Shende2003}.

\subsection{Quantum cost}\label{sec:prelim:qc}

The quantum cost $\QC(g)$ of a gate is the number of elementary quantum gates (single-qubit gates and two-qubit
controlled gates) in its realization \cite{Barenco1995}. Table~\ref{tab:qcosts} gives the values. The quantum cost
of a circuit $\Circ=(g_1,\dots,g_m)$ is $|\Circ|:=\sum_{i=1}^{m}\QC(g_i)$. A circuit of $\pi$ is \emph{optimal} if no
circuit of $\pi$ has a smaller quantum cost, and $\QC(\pi)$ denotes the cost of an optimal circuit of $\pi$. An optimal circuit exists
because every function has a circuit and costs are non-negative integers.

The costs in Table~\ref{tab:qcosts} are the numbers of gates in exact realizations of the library gates by $\NOT$,
$\CNOT$ and the controlled-$V$ and controlled-$V^\dagger$ gates, where $V^2=\NOT$ (the NCV library). A Toffoli gate with
two controls needs $5$ such gates \cite{Barenco1995}, a Peres gate $4$ \cite{Maslov2003}, and a Toffoli gate with three
controls $13$, the value $2^{k+1}-3$ for $k=3$ controls of the construction in \cite{Barenco1995}. Each of these circuits
realizes its gate exactly as a unitary, not up to a relative phase. For the Toffoli and Peres gates the numbers are
minimal among NCV circuits with binary-valued controls \cite{Hung2006}. For $\Toff_4$ the value $13$ is the cost of the
best known construction, and we use it as the fixed cost of this library gate. Accordingly, an optimum in this paper is
optimal among circuits of library gates with these costs and without additional lines. It is not a statement about the
smallest number of elementary quantum gates over all quantum circuits, which may, for example, use ancillary qubits or
gates outside the library.

The Peres gate $\Per(l_1,l_2;t)$ realizes the same function as the circuit built from $(\Toff_3(l_1,l_2;t)$, $\CNOT(l_1;l_2))$, and,
similarly, $\Per^{-1}(l_1,l_2;t)$ the same as $(\CNOT(l_1;l_2),\Toff_3(l_1,l_2;t))$. These circuits cost $5+1=6$, the Peres gate
only $4$ \cite{Maslov2003}. The choice of the library therefore changes the optimal circuits. In particular, Peres gates often replace
a Toffoli gate together with a $\CNOT$, and optimal circuits consist mostly of Peres gates (Section~\ref{sec:results:peres}).

A circuit of $\pi$ only bounds $\QC(\pi)$ from above, whereas a statement $\QC(\pi)=c$ requires, in addition, that no circuit of
$\pi$ costs less than $c$. Proving such lower bounds is the purpose of the search described below.

\begin{table}[!h]
\centering
\caption{The gate library on four lines and the quantum cost of its gates \cite{Barenco1995,Maslov2003,Hung2006}. A
Peres gate is counted once for each of its $4$ targets and $3\cdot 2$ ordered pairs $(l_1,l_2)$.}\label{tab:qcosts}
\begin{tabular}{lcc}
\toprule
gate $g$ & gates in $\Lib$ & $\QC(g)$ \\
\midrule
$\NOT$ & $4$ & $1$ \\
$\CNOT$ & $12$ & $1$ \\
$\Toff_3$ & $12$ & $5$ \\
$\Per$, $\Per^{-1}$ & $24+24$ & $4$ \\
$\Toff_4$ & $4$ & $13$ \\
\bottomrule
\end{tabular}
\end{table}

\subsection{Synthesis as a shortest-path problem}\label{sec:prelim:search}

The \emph{synthesis graph} $G$ has the reversible functions as vertices and, for every vertex $\sigma$ and every library
gate $g$, an edge $\sigma\to\sigma\pi_g$ labeled $g$, of weight $\QC(g)$. A vertex of $G$ is called a \emph{state}
when it is visited by a search, and $d(\sigma,\rho)$ denotes the minimum weight of a path from $\sigma$ to $\rho$.

Every library gate $g$ has its inverse $g^{-1}$ in the library, with the same quantum cost (Toffoli gates are
self-inverse, and $\Per$ and $\Per^{-1}$ are inverse to each other). Hence a path from $\sigma$ to $\id$ with edge labels
$g_1,\dots,g_m$ corresponds to the circuit $(g_1^{-1},\dots,g_m^{-1})$ of $\sigma$ of the same cost, and conversely, so
that
\[
  d(\sigma,\id)=\QC(\sigma).
\]
Finding an optimal circuit of a function $\pi$ is therefore a shortest-path problem from $\pi$ to $\id$ in $G$, and every
state $\sigma$ on a path is the reversible function that remains to be realized. A function $h$ on the states is an
\emph{admissible heuristic} if $h(\sigma)\le d(\sigma,\id)$ for every state $\sigma$. A* search with an admissible
heuristic returns a shortest path \cite{Hart1968}.

\subsection{State representation}\label{sec:prelim:state}

The \emph{$j$-th column} of a reversible function $\sigma$ is the Boolean function $\sigma_j:\F^4\to\F$ that maps a row
$x$ to the bit on line $j$ of $\sigma(x)$, and a reversible function is determined by its four columns. A Boolean function on
$\F^4$ is \emph{balanced} if it takes the value $1$ in exactly $8$ rows. Every column of a reversible function is
balanced, because exactly half of the outputs $0,\dots,15$ have the bit $1$ on line $j$. There are
$\binom{16}{8}=12\,870$ balanced Boolean functions.

We encode a column $\sigma_j$ as the $16$-bit integer
\[
  c_j(\sigma):=\sum_{x=0}^{15}\sigma_j(x)\,2^{15-x},
\]
and a state $\sigma$ as the four integers $(c_1(\sigma),\dots,c_4(\sigma))$, packed into one $64$-bit key. The
identity has the columns $c_1(\id)=255$, $c_2(\id)=3855$, $c_3(\id)=13107$ and $c_4(\id)=21845$.

The action of a gate on a state is a permutation of rows, and it is convenient to write it as a matrix product
\cite{PodlaskiIfCoLog2021}. The \emph{truth-table matrix} of a reversible function $\sigma$ is the matrix
$T_\sigma\in\F^{16\times 4}$ whose $j$-th column is the truth table of the column $\sigma_j$, i.e.,\ with the entry
$\sigma_j(x)$ in row $x$ and column $j$. For a reversible function $\rho$, let $P_\rho\in\F^{16\times 16}$ be the
permutation matrix with the entry $1$ in row $x$ and column $\rho(x)$, for every row $x$, and $0$ elsewhere. Then
\begin{equation}\label{eq:matrix}
  T_{\sigma\rho}=P_\rho\,T_\sigma
\end{equation}
for all reversible functions $\sigma$ and $\rho$ (Lemma~\ref{lem:matrix} in Appendix~\ref{app:proofs}). An edge
$\sigma\to\sigma\pi_g$ of $G$ therefore multiplies the state $T_\sigma$ from the left by the permutation matrix
$P_{\pi_g}$. Hence the $j$-th column of $\sigma\pi_g$ is $P_{\pi_g}$ times the $j$-th column of $\sigma$, and it depends only on
that column and on $g$. The search and both lower bounds below rely on this property. A gate composed on the outputs,
$\pi_g\sigma$, would instead mix the columns (the $2$nd column of $\pi_{\CNOT(1;2)}\,\sigma$ is $\sigma_1\oplus\sigma_2$).
This is why the edges of $G$ compose the gate on the inputs. In the Walsh--Hadamard representation of the columns, too,
a gate acts on each column separately \cite{PodlaskiIfCoLog2021}.

\subsection{Parity of gates}\label{sec:prelim:parity}

A permutation of a finite set is \emph{even} or \emph{odd} according to the parity of the number of factors in any of its
decompositions into transpositions (exchanges of two elements), and the sign is multiplicative \cite{DummitFoote2004}. On four
lines the function realized by a Toffoli gate $\Toff_k$ is odd if and only if $k=4$, and the Peres gates are even
\cite{PodlaskiMaxToffoli2026}. The gates $\Toff_4$ are therefore the only odd library gates. Hence the parity of a state
changes along an edge $\sigma\to\sigma\pi_g$ if and only if $g$ is a $\Toff_4$ gate, and every circuit of an odd function
contains a $\Toff_4$ gate.

\section{Admissible lower bounds}\label{sec:bounds}

This section describes the heuristic $h$ used by the search. It combines two precomputed tables, a two-column table
(Section~\ref{sec:bounds:pair}) and a perimeter around the identity (Section~\ref{sec:bounds:endgame}), with a bound for odd states
(Section~\ref{sec:bounds:parity}). Section~\ref{sec:bounds:maxtoffoli} explains why the search omits $\Toff_4$ gates in even states. Each part
is a lower bound on the distance $d(\sigma,\id)$ of Section~\ref{sec:prelim:search}. Appendix~\ref{app:proofs} collects the formal arguments.

\subsection{Two-column pattern database}\label{sec:bounds:pair}

A pattern database \cite{Culberson1998} is a lower bound obtained by solving a smaller version of the problem exactly.
Only a part of the state is kept, the shortest distances in the reduced problem are computed in advance for every
possible part, and the search reads them from a table. Every solution of the full problem also solves the reduced one,
so the stored distances never exceed the true distance. Here we keep a pair of columns $(\sigma_i,\sigma_j)$, $i\ne j$, of a state $\sigma$ and ignore the other two.

The reduced problem is well defined because of the property shown in Section~\ref{sec:prelim:state}. A gate permutes the
rows of the truth-table matrix $T_\sigma$, so the new values of the columns $i$ and $j$ depend only on their old values
and on the gate, not on the other two columns. A circuit that turns $\sigma$ into $\id$ therefore moves the pair
$(\sigma_i,\sigma_j)$ step by step to the pair $(\id_i,\id_j)$ of columns of the identity, at the same cost. Moving the
pair alone can be cheaper, because the other two columns may end in any state.

Formally, a pair of balanced Boolean functions $(a,b)$ is a \emph{column pair} if $a$ and $b$ are two columns of some
reversible function. Equivalently, each of the four combinations of values of $(a(x),b(x))$ occurs in exactly four
rows~$x$. There are $12\,870\cdot\binom{8}{4}^2=63\,063\,000$ column pairs. The \emph{pair graph} $G^{(2)}$ has the
column pairs as vertices and, for every column pair $(a,b)$ and every library gate $g$, an edge
$(a,b)\to(P_{\pi_g}a,\,P_{\pi_g}b)$ of weight $\QC(g)$, where a column is identified with its truth table, a vector in
$\F^{16}$. Let $D(a,b)$ be the minimum weight of a path in $G^{(2)}$ from $(a,b)$ to any of the $12$ pairs
$(\id_k,\id_l)$, $k\ne l$, of columns of the identity. Any target pair is allowed, not only $(\id_i,\id_j)$, so that $D$
does not depend on the positions $i$ and $j$ and one table serves all six pairs of columns. The bound remains valid,
since $(\id_i,\id_j)$ is one of the targets.

The \emph{two-column bound} is the largest of the six values,
\[
  h_{\mathrm{pair}}(\sigma):=\max_{1\le i<j\le 4}D(\sigma_i,\sigma_j).
\]
Each value is a lower bound on $d(\sigma,\id)$ by the argument above (Lemma~\ref{lem:pair}), and so is their maximum.
The six values cannot be added. Additive pattern databases \cite{Korf2002} require that each move changes only one
part of the state, whereas a gate permutes the rows of all four columns at once, so the same gate would be counted in
the distance of every pair.

Since every library gate has an inverse of the same cost, distances in $G^{(2)}$ are symmetric, and $D$ is computed by
one Dijkstra search in $G^{(2)}$ started from the $12$ pairs $(\id_k,\id_l)$. The set of these targets is closed under
exchanging the two columns, so $D(a,b)=D(b,a)$, and the table stores one value for each of the $31\,531\,500$ unordered
pairs $\{a,b\}$, one byte per value (about $32$\,MB). The values range from $0$ to $21$, and about $89\%$ of the pairs
have $D$ between $15$ and $19$. Optimal costs of the benchmark functions reach $36$ (Section~\ref{sec:results}), so the
two-column bound alone is far from exact for expensive functions. It is complemented by the perimeter near the identity
(Section~\ref{sec:bounds:endgame}) and by the parity bound for odd functions (Section~\ref{sec:bounds:parity}).

\subsection{Perimeter around the identity}\label{sec:bounds:endgame}

Let $R$ be a non-negative integer. The \emph{perimeter} of radius $R$ around the identity is the set
$B_R:=\{\sigma : d(\sigma,\id)\le R\}$, stored as a table of its states together with their exact distances
$d(\sigma,\id)$. We compute it by a Dijkstra search in $G$ from $\id$, stopped at distance $R$. By the symmetry of $d$
this gives the distances to $\id$. This is a simple form of perimeter search \cite{Dillenburg1994,Manzini1995}. We use
only the exact distances inside the perimeter and the bound $R+1$ outside it, not the front-to-front estimate through
the perimeter states used there.
We use $R=12$ and explain the choice below. For a state $\sigma$,
\[
  h_{\mathrm{end}}(\sigma):=
  \begin{cases}
    d(\sigma,\id) & \text{if } \sigma\in B_{12},\\
    13 & \text{otherwise}
  \end{cases}
\]
is admissible. It is exact on the perimeter, and since $B_{12}$ contains every state at distance at most $12$, a state
outside it has $d(\sigma,\id)\ge 13$.

The radius $R=12$ is one less than $\QC(\Toff_4)=13$, the cost of the most expensive gate. For example, the perimeter contains
every function with a circuit of two $\Toff_3$ gates and two linear ($\NOT$ or $\CNOT$) gates, $5+5+1+1=12$, or of
three Peres gates, $3\cdot 4=12$. A path of weight at most $12$
therefore contains no $\Toff_4$ gate, so the perimeter is built from the remaining $76$ gates of the library alone, and
since all of them are even (Section~\ref{sec:prelim:parity}), $B_{12}$ consists of even functions only. It contains
less than one hundred-thousandth of all $16!/2\approx 1.05\cdot 10^{13}$ even functions,
and its table occupies about $0.8$\,GB. Table~\ref{tab:perimeter} gives the number of states at distances $9$ to $12$. From
$R=9$ on, each additional unit of cost multiplies it by a factor of $2$ to $3$, although most of the $76$ moves from a state lead to states that are already
in the perimeter. A larger radius would make the table several times larger, while $R=12$ already gives the bound $13$
outside the perimeter, the cost of a single $\Toff_4$ gate. The radius $12$ is therefore a compromise between the
memory used by the table and the strength of the bound.

\input{tab_perimeter}

\subsection{Combined bound}\label{sec:bounds:combined}

The \emph{base heuristic} is
\[
  h_0(\sigma):=\max\bigl(h_{\mathrm{pair}}(\sigma),\,h_{\mathrm{end}}(\sigma)\bigr).
\]
It is admissible as the maximum of two admissible heuristics, and it equals $d(\sigma,\id)$ on the perimeter $B_{12}$.

\subsection{Parity--transposition bound}\label{sec:bounds:parity}

A \emph{transposition of rows} is a reversible function $\tau$ that exchanges two distinct rows and fixes every other
row. The truth table of $\sigma\tau$ is that of $\sigma$ with the entries in these two rows exchanged.

An optimal circuit of an odd state $\sigma$ contains a gate $\Toff_4$ (Section~\ref{sec:prelim:parity}). Deleting this gate
saves $\QC(\Toff_4)=13$ and leaves a circuit of a function that differs from $\sigma$ only by an exchange of two rows,
$\sigma\tau$, because the gate itself exchanges two rows (those in which its three control lines carry~$1$). Hence
\[
  d(\sigma,\id)\ \ge\ \QC(\Toff_4)+\min_{\tau}\,d(\sigma\tau,\id),
\]
the minimum taken over all $\binom{16}{2}=120$ transpositions of rows (Lemma~\ref{lem:parity_bound}), and for every
admissible heuristic $h$ the value
\[
  h_{\mathrm{odd}}(\sigma):=\QC(\Toff_4)+\min_{\tau}\,h(\sigma\tau)
\]
is a lower bound on $d(\sigma,\id)$. For an even state  $\sigma$ the search uses $h_0$, and $\max\bigl(h_0(\sigma),\,\QC(\Toff_4)+\min_\tau h_0(\sigma\tau)\bigr)$ for an odd state. The bound costs one
evaluation of $h_0$ per transposition of rows.

\subsection{Omitting $\Toff_4$ gates in even states}\label{sec:bounds:maxtoffoli}

\begin{theorem}[\cite{PodlaskiMaxToffoli2026}]\label{thm:maxtoffoli}
Every optimal circuit of an even reversible function contains no gate $\Toff_4$, and every optimal circuit of an odd
reversible function contains exactly one gate $\Toff_4$.
\end{theorem}

Since a state is the reversible function that remains to be realized (Section~\ref{sec:prelim:search}), the theorem
applied to an even state shows that no shortest path from it to $\id$ uses an edge labeled $\Toff_4$. An exact search may therefore omit these gates \cite{PodlaskiMaxToffoli2026}. Our search does not apply $\Toff_4$ gates to even states,
so such children are never generated.

\begin{algorithm*}[t]
\caption{Layered A* from $\pi$ to $\id$ with an admissible heuristic $h$ and an upper bound $U\ge d(\pi,\id)$, possibly $U=\infty$}
\label{alg:layered}
\begin{algorithmic}[1]
\State put the record $(\pi,0,-,-)$ into the bucket $(h(\pi),0)$; the closed set is empty
\While{some bucket is non-empty}
  \State $(f,-g)\gets$ the lexicographically smallest index of a non-empty bucket\label{alg:pop}
  \If{$f\ge U$} \Return ``$d(\pi,\id)=U$''\label{alg:stopU}
  \EndIf
  \State remove the bucket $(f,-g)$; keep one record for each of its states\label{alg:remove}
  \State discard every record whose state is closed with a weight $\le g$\label{alg:dupopen}
  \If{a record of $\id$ remains} \Return the path to it, read from the closed set\label{alg:goal}
  \EndIf
  \State close all remaining records with the weight $g$\label{alg:close}
  \ForAll{remaining records $(\sigma,g,\cdot,\cdot)$ and library gates $a$, except $\Toff_4$ when $\sigma$ is even}\label{alg:expand}
    \State $\sigma'\gets\sigma\pi_a$;\quad $g'\gets g+\QC(a)$;\quad $f'\gets\max\bigl(f,\ g'+h(\sigma')\bigr)$\label{alg:child}
    \If{$f'<U$ and $\sigma'$ is not closed with a weight $\le g'$}\label{alg:dupchild}
      \State put the record $(\sigma',g',\sigma,a)$ into the bucket $(f',-g')$
    \EndIf
  \EndFor
\EndWhile
\State \Return ``$d(\pi,\id)\ge U$''
\end{algorithmic}
\end{algorithm*}

\section{Layered A*}\label{sec:layered}

The search finds a shortest path from a reversible function $\pi$ to $\id$ in the graph $G$ (Section~\ref{sec:prelim:search}),
without the $\Toff_4$ edges of even states (Section~\ref{sec:bounds:maxtoffoli}) and the heuristic $h$ of Section~\ref{sec:bounds}. It is
A* \cite{Hart1968} reorganized so that all work is done on whole sets of states at once. The open states are grouped
into buckets of equal priority, and a whole bucket is expanded in one step.

\subsection{The algorithm}\label{sec:layered:buckets}

A \emph{record} is a tuple $(\sigma,g,\sigma',a)$ consisting of a state $\sigma$, the weight $g$ of the path by which it was reached,
its predecessor $\sigma'$ and the label $a$ of the last edge. Every record has a priority $f$, defined in
Algorithm~\ref{alg:layered}. The open records are kept in buckets indexed by $(f,-g)$. The \emph{closed set} maps every
expanded state to the weight $g$ with which it was last expanded, its predecessor and the label of the last edge.

Buckets of equal priority for integer costs go back to Dial's bucket queue \cite{Dial1969}, and expanding whole buckets of
states is the basis of external-memory A* \cite{Edelkamp2004}. The design choices of Algorithm~\ref{alg:layered} are the
following.

\emph{Order inside a layer.} All records of priority $f$ form the \emph{layer} $f$, expanded in order of decreasing $g$.
Preferring larger $g$ among equal $f$ is a common tie-breaking rule of A* \cite{Asai2017}. Let
$C^\ast:=d(\pi,\id)$. A record of the identity with $g=C^\ast$ has $f=C^\ast$ (Lemma~\ref{lem:optimal_records}), so it
lies in the first bucket $(C^\ast,-C^\ast)$ of the layer $C^\ast$ and is removed right after the bucket that generated it, and the search stops without expanding the rest of that layer.

\emph{Pathmax and reopening.} Line~\ref{alg:child} uses pathmax \cite{Mero1984}. A state reached with a smaller weight
than the one with which it was closed passes the tests in lines~\ref{alg:dupopen} and~\ref{alg:dupchild} and is
expanded again (reopened). Both are needed because the bound of Section~\ref{sec:bounds:parity} makes $h$ admissible but
not necessarily consistent \cite{Felner2011}.

\emph{Upper bound.} As in breadth-first branch-and-bound search \cite{Zhou2006}, children with $f'\ge U$ are not stored.
A bound $U$, the cost of a known circuit of $\pi$, only reduces the memory, since with or without it the search stops at
the identity without expanding the rest of the optimal layer.

The path returned in line~\ref{alg:goal} is read by following predecessors. Its labels, inverted, form an optimal circuit
of $\pi$ (Section~\ref{sec:prelim:search}).

\subsection{Batched parallel expansion}\label{sec:layered:expansion}

The loop of lines~\ref{alg:expand}--\ref{alg:dupchild} is executed for a whole bucket at once. We split the bucket into chunks of records, which worker processes expand independently. The workers share the precomputed tables and only read them. By \eqref{eq:matrix}, the columns of a child $\sigma\pi_a$ are obtained from the columns of $\sigma$ separately,
so for each library gate $a$ a table maps the encoding of a column to the encoding of $P_{\pi_a}$ applied to it. A child
is computed by four table lookups. The parity of a child is the parity of its parent, changed if
and only if $a$ is a gate $\Toff_4$ (Section~\ref{sec:prelim:parity}). The heuristic of all children of a chunk is
evaluated by array operations on the tables of Section~\ref{sec:bounds}. The closed set is stored as a few sorted arrays
of keys, merged when they reach similar sizes. A lookup is a binary search in each array.

\subsection{Correctness}\label{sec:layered:correctness}

With an admissible heuristic, Algorithm~\ref{alg:layered} is exact, i.e., if it returns a path, the path is a shortest one,
of weight $C^\ast$, and if it returns in line~\ref{alg:stopU}, then $C^\ast=U$ (Theorem~\ref{thm:layered} in
Appendix~\ref{app:proofs}). The argument is the classical one for A*. As long as the identity has not been reached with
$g=C^\ast$, some state of an optimal path lies in a bucket with $f\le C^\ast$, so no bucket with a larger priority is
removed first. The two departures from textbook A*, expanding whole buckets and omitting the $\Toff_4$ edges of even
states, preserve this invariant. The latter preserves it because, by Theorem~\ref{thm:maxtoffoli}, some optimal path uses no
omitted edge. If the search is interrupted (by a memory or time limit), the index $f$ of the next bucket is a lower
bound on $C^\ast$, by the same argument.

\section{Verification}\label{sec:verification}

A result $\QC(\pi)=c$ consists of two claims, namely that a circuit of $\pi$ of cost $c$ exists (the upper bound) and that no circuit
of $\pi$ costs less than $c$ (the lower bound). The first claim is certified by the circuit itself and can be checked
independently of the search. The second rests on Theorem~\ref{thm:layered}, i.e.,\ on the correctness of the program that
computes the heuristic and of the tables it uses. The mathematics of Sections~\ref{sec:bounds} and~\ref{sec:layered}
does not certify the program. This section describes how we checked both sides.

\subsection{Upper-bound side: independent circuit simulation}\label{sec:verification:circuits}

Every reported circuit is checked by a stand-alone program that shares no code with the search. It reads the
truth table of $\pi$ (Appendix~\ref{app:functions}), applies the gates of the circuit in order to each of the $16$ rows
(line~$1$ is the most significant bit, Section~\ref{sec:prelim:library}), compares the result with $\pi$ row by row, and
recomputes the cost of the circuit from Table~\ref{tab:qcosts}. All $56$ circuits of Section~\ref{sec:results} pass
this check, and the recomputed costs equal the reported ones.

\subsection{Lower-bound side: admissibility checks}\label{sec:verification:bounds}

The lower bound is correct if the program computes, for every state it evaluates, a value not larger than
$d(\sigma,\id)$. We check the three ingredients of this computation separately.

\emph{Tables.} The two-column table $D$ and the perimeter $B_{12}$ are rebuilt by an independent program that works
directly on the truth tables of reversible functions (permutations of the $16$ rows) and applies the gates by their
definitions in Section~\ref{sec:prelim:library}, without the column encoding and the gate tables of the search. The
rebuilt tables are compared with the tables used by the search entry by entry. Both tables agree completely. The
table $D$ has the same value for all $63\,063\,000$ column pairs, and the perimeter contains the same
$86\,845\,014$ states with the same distances.

\emph{Exhaustive check on the perimeter.} On $B_{12}$ the exact distance $d(\sigma,\id)$ is known, so we check $h_{\mathrm{pair}}(\sigma)\le d(\sigma,\id)$ for every state of $B_{12}$ and compare the value of $h$ computed by the search with $d(\sigma,\id)$ on all of them.
The bound $h_{\mathrm{pair}}$ never exceeds the distance, and the heuristic of the search equals $d(\sigma,\id)$ on
all $86\,845\,014$ states.

\emph{Random states with known circuits.} Outside the perimeter $d(\sigma,\id)$ is unknown, but every circuit of $\sigma$
bounds it from above. We generate random circuits and compare, for the function $\sigma$ realized by each of them, the value of $h$ computed by the search with the cost of the circuit. A larger value would prove an error.
We used $10^6$ circuits of $1$ to $20$ gates drawn uniformly from the $80$ library gates, with costs up to $141$.
About $30\%$ of them realize odd functions, so we also test the parity--transposition bound. In addition, we
took every contiguous segment of the $56$ certified circuits, $2\,488$ circuits in total. The heuristic never
exceeded the cost of the circuit. It equaled the cost for $125\,080$ random circuits and for $1\,942$ segments, so
the test also covers states where the bound is tight. The programs and their output are part of the archive
described in the Data Availability statement.

\section{Experimental results}\label{sec:results}
\input{tab_benchmarks}

\subsection{Benchmark set and specification conventions}\label{sec:results:benchmarks}

The benchmark set consists of three groups of $4\times 4$ reversible functions, the blocks of
Table~\ref{tab:benchmarks}, where each function is cited next to its name with the publication that introduced it:
\begin{itemize}
  \item classical benchmarks, collected in \cite{RevLib2008,Maslov_web}, among them the five classes of functions
        that require $15$ gates \cite{Golubitsky2012};
  \item test functions of earlier work on quantum-cost synthesis: APP2.1--APP2.13, random circuits of
        \cite{Younes2011}, and $f_1$, $f_2$, $g_1$--$g_{12}$, for which \cite{Yang2008} searched for optimal circuits
        built from Peres gates;
  \item further functions from the tables of \cite{Li2014}.
\end{itemize}
A function is given by its truth table with the conventions of Section~\ref{sec:prelim:library}, i.e., row $x$ is the input
$x=\sum_j x_j2^{4-j}$, line~$1$ carries the most significant bit, and the gates of a circuit are applied from left to
right. Benchmark files in the literature differ in these conventions (bit order, direction of the circuit), and a function
read with the wrong convention is in general a different function with a different cost. To make the names
unambiguous, Appendix~\ref{app:functions} lists the truth table and a certified optimal circuit of every function used in
this section.

\subsection{Certified QC optima}\label{sec:results:optima}

Table~\ref{tab:benchmarks} lists all benchmark functions. For every function the search certified the
optimum (Theorem~\ref{thm:layered}), and the circuit passed the independent check of
Section~\ref{sec:verification:circuits}. The column $\Toff_4$ gives the number of gates $\Toff_4$ in the optimal circuit.

\subsection{Hard odd functions}\label{sec:results:hard}

The most expensive functions of Table~\ref{tab:benchmarks} are odd, and their optimal circuits contain exactly one gate
$\Toff_4$, in accordance with Theorem~\ref{thm:maxtoffoli}.

Table~\ref{tab:ablation} shows what each part of the heuristic contributes. For every function we follow its certified
optimal circuit and compare the remaining optimal cost of each state with three nested lower bounds. For the odd
functions the two-column bound alone is on average $12.3$ below the optimum, close to the cost $13$ of the $\Toff_4$ gate
that every circuit of an odd function contains. The parity--transposition bound of Section~\ref{sec:bounds:parity} closes
most of this gap. It lifts the value of the function itself to $3.5$ below the optimum on average (for mod10\_171 from
$18$ to $30$, with the optimum $32$), and for $17$ of the $21$ odd functions it is larger than $h_0$ on every odd state of
the optimal path. For the even functions the perimeter matters near the end of the path, where it gives the exact
remaining cost on about two thirds of the states. Omitting $\Toff_4$ gates in even states is a pruning of edges rather than
a bound, so the table does not measure it. It removes $4$ of the $80$ library gates from the expansion of every even
state.

\input{tab_ablation_summary}

\subsection{Comparison with the literature}\label{sec:results:literature}

The closest earlier work is \cite{Li2014}, which uses the same gate library and costs. Of our benchmark functions,
$44$ appear in its tables. For $42$ of them the circuit reported there already has the optimal cost, but its authors could
not prove this, since only their circuits of up to eight gates are guaranteed to be optimal. Our search certifies these
$42$ values. For the remaining two functions, 4b15g\_1 and 4b15g\_5, the optimum is lower than the published value, $36$ instead of $37$ and $27$ instead of $28$.

Eleven of the functions APP2.1--APP2.13 are not considered in \cite{Li2014}. For them the best published circuits are
those of \cite{Wang2015}, which optimize the cost in the library without Peres gates, and for APP2.6 the circuit of
\cite{Younes2011}. Even after merging each Toffoli gate with an adjacent $\CNOT$ gate into a Peres gate, a step not
performed in \cite{Wang2015}, these circuits are more expensive than the optimum for nine of the eleven functions, by
up to $8$. For APP2.9 and APP2.12 they are optimal. No published value is below the certified optimum, which is
consistent with the lower bounds.

\subsection{Effect of the Peres gates}\label{sec:results:peres}

Table~\ref{tab:gates} counts the gate types in all certified optimal circuits. With Peres gates in the library, a gate
with two control lines is almost always a Peres gate. A $\Toff_3$ gate occurs only rarely. Without Peres gates, the same
role is taken by $\Toff_3$ gates.

\input{tab_gates}

\subsection{Running time and memory}\label{sec:results:performance}

We ran all searches on one machine with an AMD Ryzen~9 3900X processor (12 cores, 24 threads) and 128\,GB of memory,
in Python~3.10 with NumPy~1.24, using 12 worker processes and no upper bound ($U=\infty$).
Table~\ref{tab:benchmarks} gives the running time of every search. The median time is $0.4$\,s, and every function is
certified within $42$\,s (4b15g\_5). All $56$ functions take $262$\,s together. For comparison, Li et
al.~\cite{Li2014} report an average of $236$\,s per function (at most $645$\,s) on an Intel Xeon E5405 with $4$\,GB of
memory, after building their database once in about $20$ hours, and their circuits of more than eight gates are not
proven optimal.

The memory is dominated by the precomputed tables. The perimeter $B_{12}$ is stored as $8$-byte keys with $1$-byte
distances, about $0.75$\,GB, and the two-column table takes $0.15$\,GB. The worker processes share both tables. The open
and closed sets of the search stay below $0.71$\,GB for every function (the largest is 4b15g\_5). The main process
needs at most $2.9$\,GB in total and each worker process at most $1.0$\,GB, and the whole machine never used more than
$4\%$ of its memory during the runs. Building the tables takes about $1.4$ hours for the perimeter
and about one hour for the two-column table. We compute them once and reuse them for all functions.

\FloatBarrier
\section{Conclusions}\label{sec:conclusions}

We have computed and certified the minimum quantum cost of $4$-bit reversible functions in a library with Peres gates.
The search is A* with admissible lower bounds designed for the quantum cost, reorganized into Layered A*, which
processes whole buckets of states at once. The most expensive benchmarks are odd functions. For them the
parity--transposition bound, together with omitting $\Toff_4$ gates in even states, uses the structure of optimal
circuits given by the theorem on $\Toff_4$ gates. We certify the optimum of every benchmark on one workstation. Most of these optima had been reached by
\cite{Li2014} without a proof. We prove them and lower the best known cost of two of its functions and of nine
functions whose published circuits did not use Peres gates. The truth tables and the optimal circuits in
Appendix~\ref{app:functions} make the upper-bound side of every result checkable by hand. The lower-bound side rests on
the arguments of Appendix~\ref{app:proofs} and on the independent checks of Section~\ref{sec:verification}.

The certified optima can serve as exact reference values for heuristic synthesis methods, which so far could only be
compared with each other. They also show how much the choice of the library matters. With Peres gates available, a
gate with two control lines in an optimal circuit is almost always a Peres gate (Section~\ref{sec:results:peres}).

The method is specific to four lines. The perimeter and the two-column table are precomputed for $n=4$, and for $n=5$
the number of states grows to $32!\approx 2.6\cdot 10^{35}$, far beyond exhaustive certification. Exact results for
larger $n$ will therefore need stronger lower bounds. Where exact certification is out of reach, methods based on
machine learning or reinforcement learning may complement exact search. We leave both to future work.

\appendix
\section{Mathematical justification of the lower bounds and of the search}\label{app:proofs}

This appendix gives the formal arguments behind Sections~\ref{sec:prelim:state}, \ref{sec:bounds} and
\ref{sec:layered:correctness}. The notation is that of Section~\ref{sec:prelim}.

\subsection{Gates act on each column separately}

The truth-table matrix $T_\sigma$ and the permutation matrix $P_\rho$ are defined in Section~\ref{sec:prelim:state}.

\begin{lemma}[Gates as matrix multiplication]\label{lem:matrix}
Let $\sigma$ and $\rho$ be reversible functions. Then $T_{\sigma\rho}=P_\rho T_\sigma$. In particular, for
every library gate $g$ the edge $\sigma\to\sigma\pi_g$ of $G$ multiplies $T_\sigma$ from the left by $P_{\pi_g}$, and the
$j$-th column of $T_{\sigma\pi_g}$ is $P_{\pi_g}$ times the $j$-th column of $T_\sigma$. It depends only on the $j$-th
column of $T_\sigma$ and on $g$.
\end{lemma}

\begin{proof}
The entry of $P_\rho T_\sigma$ in row $x$ and column $j$ is $\sum_{y}(P_\rho)_{x,y}\,\sigma_j(y)=\sigma_j(\rho(x))$,
which is the bit on line $j$ of $\sigma(\rho(x))$, i.e.,\ the entry of $T_{\sigma\rho}$ in row $x$ and column $j$.
\end{proof}

Let $d^{(2)}$ denote the minimum weight of a path in the pair graph $G^{(2)}$ of Section~\ref{sec:bounds:pair}.

\subsection{Two-column bound}

\begin{lemma}[Two-column bound]\label{lem:pair}
For every reversible function $\sigma$ and all lines $i\ne j$, $D(\sigma_i,\sigma_j)\le d(\sigma,\id)$. Hence
$h_{\mathrm{pair}}$ is an admissible heuristic.
\end{lemma}

\begin{proof}
Let $\sigma=\sigma^{0}\to\sigma^{1}\to\cdots\to\sigma^{m}=\id$ be a shortest path in $G$ with labels $g_1,\dots,g_m$. By
Lemma~\ref{lem:matrix}, the $i$-th and $j$-th columns of $\sigma^{r}$ are obtained from those of $\sigma^{r-1}$ by
multiplication with $P_{\pi_{g_r}}$, so $(\sigma^{r-1}_i,\sigma^{r-1}_j)\to(\sigma^{r}_i,\sigma^{r}_j)$ is an edge of
$G^{(2)}$ of weight $\QC(g_r)$. These edges form a path in $G^{(2)}$ from $(\sigma_i,\sigma_j)$ to $(\id_i,\id_j)$ of
weight $d(\sigma,\id)$. Hence $D(\sigma_i,\sigma_j)\le d^{(2)}\bigl((\sigma_i,\sigma_j),(\id_i,\id_j)\bigr)\le
d(\sigma,\id)$. The maximum of lower bounds is a lower bound.
\end{proof}

\subsection{Parity--transposition bound}

\begin{lemma}[Parity--transposition bound]\label{lem:parity_bound}
Let $\sigma$ be an odd reversible function. Then
\[
  d(\sigma,\id)\ \ge\ \QC(\Toff_4)+\min_{\tau}\,d(\sigma\tau,\id),
\]
where the minimum is taken over all transpositions of rows. Consequently, for every admissible heuristic $h$,
$h_{\mathrm{odd}}(\sigma)=\QC(\Toff_4)+\min_{\tau}h(\sigma\tau)$ is a lower bound on $d(\sigma,\id)$.
\end{lemma}

\begin{proof}
Let $\Circ$ be an optimal circuit of $\sigma$. Since $\sigma$ is odd, $\Circ$ contains a gate $\Toff_4$
(Section~\ref{sec:prelim:parity}). Write $\Circ$ as a circuit $\Circ_A$, followed by this gate $g$, followed by a circuit
$\Circ_B$. Then $\sigma=\pi_{\Circ_B}\pi_g\pi_{\Circ_A}$, and the circuit $\Circ'$ consisting of $\Circ_A$ followed by
$\Circ_B$ realizes
\[
  \pi_{\Circ_B}\pi_{\Circ_A}=\sigma\,\pi_{\Circ_A}^{-1}\pi_g\,\pi_{\Circ_A}.
\]
By \eqref{eq:toff_gate}, $g$ exchanges the two rows in which its three control lines carry $1$ and fixes all other
rows, so $\pi_g$ is a transposition of rows. The function
$\tau:=\pi_{\Circ_A}^{-1}\pi_g\pi_{\Circ_A}$ is a transposition of rows as well. It exchanges the rows $\pi_{\Circ_A}^{-1}(x)$ and $\pi_{\Circ_A}^{-1}(y)$,
where $x$ and $y$ are the rows exchanged by $\pi_g$, and fixes every other row. Thus $\Circ'$ is a circuit of
$\sigma\tau$, and $|\Circ'|=|\Circ|-\QC(\Toff_4)$. Since an optimal circuit of $\sigma\tau$ costs no more than $\Circ'$,
\[
  d(\sigma\tau,\id)=\QC(\sigma\tau)\le|\Circ|-\QC(\Toff_4)=d(\sigma,\id)-\QC(\Toff_4),
\]
and the minimum over all $\tau$ is at most $d(\sigma\tau,\id)$. The second statement follows from
$h(\sigma\tau)\le d(\sigma\tau,\id)$.
\end{proof}

\subsection{Correctness of Layered A*}

Let $C^\ast:=d(\pi,\id)$ as in Section~\ref{sec:layered:buckets}. Call a record \emph{optimal} if its state $\sigma$ lies
on a shortest path from $\pi$ to $\id$ that uses no omitted edge, and its weight is $g=d(\pi,\sigma)$.

\begin{lemma}\label{lem:optimal_records}
Let $h$ be admissible. Every optimal record has the priority $f\le C^\ast$.
\end{lemma}

\begin{proof}
By induction on the order in which records are created. The initial record of $\pi$ has $f=h(\pi)\le C^\ast$. Let an
optimal record of a state $\sigma\ne\pi$ be created in line~\ref{alg:child} as a child of a record of a state $\sigma'$
along an edge of weight $w$. Then $d(\pi,\sigma')+w=d(\pi,\sigma)$, the record of $\sigma'$ has $g=d(\pi,\sigma')$, and
$\sigma'$ lies on a shortest path from $\pi$ to $\id$, so this record is optimal and its priority is at most $C^\ast$ by
induction. The second term of the maximum in line~\ref{alg:child} is
$d(\pi,\sigma)+h(\sigma)\le d(\pi,\sigma)+d(\sigma,\id)=C^\ast$.
\end{proof}

\begin{theorem}\label{thm:layered}
Let $h$ be admissible. If Algorithm~\ref{alg:layered} returns a path in line~\ref{alg:goal}, the path has weight
$C^\ast$. If it returns in line~\ref{alg:stopU}, then $C^\ast=U$.
\end{theorem}

\begin{proof}
Let $\pi=\sigma^0\to\cdots\to\sigma^m=\id$ be a shortest path that uses no omitted edge. It exists by
Theorem~\ref{thm:maxtoffoli}. Before the algorithm returns, an optimal record of some $\sigma^r$ is in a bucket.
Indeed, let $r$ be the smallest index such that $\sigma^r$ has not been closed with $g=d(\pi,\sigma^r)$. Such an index exists,
since $\id$ is never closed. For $r=0$ the initial record is in a bucket. For $r>0$, the expansion of $\sigma^{r-1}$
with $g=d(\pi,\sigma^{r-1})$ created a record of $\sigma^r$ with $g=d(\pi,\sigma^r)$ in line~\ref{alg:child}. It passed
line~\ref{alg:dupchild}, because $\sigma^r$ was not closed with a weight $\le d(\pi,\sigma^r)$, and because $f'\le
C^\ast<U$ by Lemma~\ref{lem:optimal_records} whenever $C^\ast<U$. For the same reason it is not discarded in
line~\ref{alg:dupopen}, and it has not been closed, so it is still in a bucket.

Every record of the identity has $f\ge g\ge C^\ast$. Buckets are removed in order of increasing $f$, and the optimal
record above has $f\le C^\ast$. Hence a record of the identity is found in line~\ref{alg:goal} only from a bucket with
$f\le C^\ast$, which gives $g=C^\ast$. If the algorithm returns in line~\ref{alg:stopU}, all non-empty buckets have
$f\ge U$, so the optimal record above cannot exist while $C^\ast<U$. Hence $C^\ast\ge U$, and $U\ge C^\ast$ by assumption.
\end{proof}

\section{Benchmark functions and their optimal circuits}\label{app:functions}

Table~\ref{tab:functions} gives the truth table of every function used in Section~\ref{sec:results}, and
Tables~\ref{tab:circuits} and~\ref{tab:circuits_lit} an optimal circuit of each of them. These three tables are placed
at the end of the article. Each circuit realizes the truth table of its function and
has the certified quantum cost. Both facts can be checked by hand with the gate definitions of
Section~\ref{sec:prelim:library} and the costs of Table~\ref{tab:qcosts}.

\section*{Data Availability}
The truth tables of all benchmark functions and their certified optimal circuits are listed in Appendix~\ref{app:functions}
(Tables~\ref{tab:functions}, \ref{tab:circuits} and~\ref{tab:circuits_lit}). Machine-readable versions of these tables,
the logs of the searches, the verification programs of Section~\ref{sec:verification} and the search code with the
scripts that build its tables and rerun the certification are archived at Zenodo,
\url{https://doi.org/10.5281/zenodo.25491960}.

\section*{Acknowledgment}
During the preparation of this work, the author used Claude (Anthropic) as an assistant for language editing, for
drafting parts of the text throughout the article from the author's notes, and for writing and testing software, i.e.,
the implementation of the search, the verification programs, and the scripts that format the computed results into the
tables. All reported values are outputs of the computations, not of the assistant. The author developed the method, the
lower bounds and the interpretation of the results, reviewed and edited all generated text and code, and takes full
responsibility for the content of the article.

\bibliographystyle{elsarticle-num}
\bibliography{revbibl}

\input{tab_functions}

\clearpage
\input{tab_circuits}

\end{document}

%% file: tab_perimeter.tex
\begin{table}[!h]
\centering
\caption{Size of the perimeter around the identity, i.e., the number of states at distance exactly $R$ and the number $|B_R|$ of states at distance at most $R$.}\label{tab:perimeter}
\small
\begin{tabular}{rrr}
\toprule
$R$ & states at distance $R$ & $|B_R|$ \\
\midrule
9 & $3.4\cdot 10^{6}$ & $4.6\cdot 10^{6}$ \\
10 & $1.0\cdot 10^{7}$ & $1.5\cdot 10^{7}$ \\
11 & $2.1\cdot 10^{7}$ & $3.5\cdot 10^{7}$ \\
12 & $5.1\cdot 10^{7}$ & $8.7\cdot 10^{7}$ \\
\bottomrule
\end{tabular}
\end{table}

%% file: tab_benchmarks.tex
\begin{table}[!tp]
\centering
\caption{Certified QC optima of the benchmark functions (library with Peres gates).}\label{tab:benchmarks}
\footnotesize
\setlength{\tabcolsep}{3pt}
\begin{tabular}{lrrrrrr}
\toprule
function & QC & gates & $\Toff_4$ & expanded & peak open & time [s] \\
\midrule
\multicolumn{7}{l}{\emph{Classical benchmarks}} \\
hwb4~\cite{Maslov_web} & 19 & 10 & 0 & 1341 & 80114 & 0.3 \\
4\_49~\cite{Maslov_web} & 24 & 12 & 0 & 38842 & 2008712 & 1.7 \\
4\_49+hwb4~\cite{Li2008} & 25 & 13 & 0 & 85511 & 4414201 & 4.0 \\
dmasl~\cite{Maslov2011} & 23 & 8 & 0 & 9666 & 543029 & 0.7 \\
mini\_alu~\cite{RevLib2008} & 16 & 4 & 0 & 9 & 664 & 0.0 \\
nth\_prime4\_inc~\cite{Golubitsky2012} & 25 & 10 & 0 & 89635 & 4390163 & 3.9 \\
primes4~\cite{Golubitsky2010} & 21 & 9 & 0 & 4692 & 273151 & 0.4 \\
imark~\cite{Prasad2006} & 17 & 8 & 0 & 21 & 1544 & 0.0 \\
mperk~\cite{Perkowski2001} & 13 & 7 & 0 & 10 & 740 & 0.0 \\
mod10\_176~\cite{RevLib2008} & 20 & 7 & 0 & 197 & 12933 & 0.1 \\
decode42~\cite{Gupta2006} & 28 & 10 & 1 & 176 & 12886 & 0.2 \\
mod10\_171~\cite{RevLib2008} & 32 & 8 & 1 & 382 & 27198 & 0.2 \\
marab2011~\cite{Arabzadeh2013} & 27 & 12 & 0 & 521576 & 24491564 & 22.7 \\
4b15g\_1~\cite{Golubitsky2012} & 36 & 12 & 1 & 218004 & 12496344 & 32.6 \\
4b15g\_2~\cite{Golubitsky2012} & 27 & 12 & 0 & 630902 & 29023272 & 30.6 \\
4b15g\_3~\cite{Golubitsky2012} & 27 & 12 & 0 & 774043 & 35613115 & 40.4 \\
4b15g\_4~\cite{Golubitsky2012} & 34 & 13 & 1 & 12276 & 768323 & 3.7 \\
4b15g\_5~\cite{Golubitsky2012} & 27 & 12 & 0 & 803968 & 36747425 & 41.8 \\
oc5~\cite{Saeedi2007} & 32 & 11 & 1 & 2098 & 138370 & 0.6 \\
oc6~\cite{Saeedi2007} & 34 & 10 & 1 & 18532 & 1094608 & 4.2 \\
oc7~\cite{Saeedi2007} & 34 & 10 & 1 & 36207 & 2214149 & 4.0 \\
oc8~\cite{Saeedi2007} & 34 & 10 & 1 & 36732 & 2258178 & 5.9 \\
gyang~\cite{Yang2011} & 35 & 11 & 1 & 49227 & 2887723 & 13.1 \\
\midrule
\multicolumn{7}{l}{\emph{Test functions of earlier quantum-cost synthesis}} \\
APP2.1~\cite{Younes2011} & 27 & 6 & 1 & 10 & 750 & 0.0 \\
APP2.2~\cite{Younes2011} & 35 & 10 & 1 & 117537 & 6269440 & 29.0 \\
APP2.3~\cite{Younes2011} & 22 & 10 & 0 & 7310 & 435377 & 0.7 \\
APP2.4~\cite{Younes2011} & 29 & 8 & 1 & 230 & 16583 & 0.2 \\
APP2.5~\cite{Younes2011} & 23 & 8 & 0 & 8993 & 503810 & 0.7 \\
APP2.6~\cite{Younes2011} & 10 & 4 & 0 & 10 & 735 & 0.0 \\
APP2.7~\cite{Younes2011} & 20 & 8 & 0 & 423 & 28032 & 0.1 \\
APP2.8~\cite{Younes2011} & 34 & 10 & 1 & 15760 & 1011727 & 2.4 \\
APP2.9~\cite{Younes2011} & 29 & 11 & 1 & 539 & 37588 & 0.5 \\
APP2.10~\cite{Younes2011} & 31 & 10 & 1 & 877 & 58244 & 0.4 \\
APP2.11~\cite{Younes2011} & 24 & 9 & 0 & 20132 & 1110088 & 1.1 \\
APP2.12~\cite{Younes2011} & 28 & 6 & 1 & 16 & 1191 & 0.0 \\
APP2.13~\cite{Younes2011} & 35 & 8 & 1 & 25071 & 1536834 & 5.4 \\
f1~\cite{Yang2008} & 21 & 9 & 0 & 421 & 27359 & 0.1 \\
f2~\cite{Yang2008} & 23 & 11 & 0 & 5072 & 285464 & 0.3 \\
g1~\cite{Yang2008} & 10 & 4 & 0 & 4 & 298 & 0.0 \\
g2~\cite{Yang2008} & 12 & 6 & 0 & 19 & 1388 & 0.0 \\
g3~\cite{Yang2008} & 12 & 6 & 0 & 34 & 2450 & 0.0 \\
g4~\cite{Yang2008} & 16 & 7 & 0 & 47 & 3275 & 0.0 \\
g5~\cite{Yang2008} & 18 & 6 & 0 & 5103 & 297588 & 0.3 \\
g6~\cite{Yang2008} & 18 & 6 & 0 & 4210 & 248181 & 0.2 \\
g7~\cite{Yang2008} & 18 & 6 & 0 & 7133 & 403242 & 0.3 \\
g8~\cite{Yang2008} & 20 & 8 & 0 & 2700 & 158446 & 0.3 \\
g9~\cite{Yang2008} & 19 & 7 & 0 & 7216 & 407913 & 0.4 \\
g10~\cite{Yang2008} & 21 & 9 & 0 & 11474 & 626600 & 0.8 \\
g11~\cite{Yang2008} & 22 & 10 & 0 & 771 & 47080 & 0.1 \\
g12~\cite{Yang2008} & 26 & 11 & 0 & 187357 & 8781989 & 6.9 \\
\midrule
\multicolumn{7}{l}{\emph{Further functions of \cite{Li2014}}} \\
rd32~\cite{Feynman1986} & 8 & 2 & 0 & 2 & 150 & 0.0 \\
shift4~\cite{Miller2002} & 18 & 3 & 1 & 3 & 229 & 0.0 \\
4bit-7-8~\cite{Maslov_web} & 19 & 7 & 1 & 1302 & 80686 & 0.7 \\
Alhagi01~\cite{Alhagi2012} & 21 & 9 & 0 & 319 & 20906 & 0.1 \\
Perk01~\cite{Tran2013} & 26 & 7 & 1 & 114 & 8333 & 0.2 \\
Perk02~\cite{Tran2013} & 29 & 8 & 1 & 165 & 11323 & 0.1 \\
\bottomrule
\end{tabular}
\end{table}

%% file: tab_ablation_summary.tex
\begin{table}[!t]
\centering
\caption{Mean gap between the optimal cost and three nested lower bounds, at the function itself (root) and averaged over the states of its certified optimal circuit, for the 35 even and the 21 odd benchmark functions (mean optimal cost 19.9 and 30.4): the two-column bound $h_{\mathrm{pair}}$, $h_0=\max(h_{\mathrm{pair}},h_{\mathrm{end}})$, and the heuristic $h$ of the search with the parity--transposition bound.}\label{tab:ablation}
\small
\begin{tabular}{lrrrr}
\toprule
& \multicolumn{2}{c}{even} & \multicolumn{2}{c}{odd} \\
\cmidrule(lr){2-3}\cmidrule(lr){4-5}
bound & root & path & root & path \\
\midrule
$h_{\mathrm{pair}}$ & 4.1 & 1.4 & 12.3 & 4.4 \\
$h_0$ & 3.9 & 1.1 & 12.3 & 4.3 \\
$h$ & 3.9 & 1.1 & 3.5 & 1.0 \\
\bottomrule
\end{tabular}
\end{table}

%% file: tab_gates.tex
\begin{table}[!t]
\centering
\caption{Gate types in the certified optimal circuits, for the library with and without Peres gates.}\label{tab:gates}
\small
\begin{tabular}{lrrrrrr}
\toprule
library & functions & $\NOT$ & $\CNOT$ & $\Toff_3$ & Peres & $\Toff_4$ \\
\midrule
with Peres & 56 & 43 & 218 & 4 & 195 & 21 \\
without Peres & 7 & 11 & 28 & 24 & 0 & 3 \\
\bottomrule
\end{tabular}
\end{table}

%% file: tab_functions.tex
\begin{table}[!t]
\centering
\caption{Truth tables of the benchmark functions: the $x$-th hexadecimal digit is $\pi(x)$, $x=0,\dots,15$ (Section~\ref{sec:prelim:library}).}\label{tab:functions}
\footnotesize
\setlength{\tabcolsep}{4pt}
\begin{tabular}{ll}
\toprule
function & $\pi(0)\pi(1)\cdots\pi(15)$ \\
\midrule
hwb4 & \texttt{024c859b16ad3e7f} \\
4\_49 & \texttt{f1c356870ad924eb} \\
4\_49+hwb4 & \texttt{f23c591b0ae6487d} \\
dmasl & \texttt{01e34578fda69cb2} \\
mini\_alu & \texttt{012345eb86a9cfd7} \\
nth\_prime4\_inc & \texttt{02357bd14689acef} \\
primes4 & \texttt{2357bd014689acef} \\
imark & \texttt{452e036ab8f1cd79} \\
mperk & \texttt{3b2a0716f8e9d5c4} \\
mod10\_176 & \texttt{1234567890bcdefa} \\
decode42 & \texttt{1248035679abcdef} \\
mod10\_171 & \texttt{1234567890abcdef} \\
marab2011 & \texttt{43810dfa297bc5e6} \\
4b15g\_1 & \texttt{15089b2f3c46aed7} \\
4b15g\_2 & \texttt{1904a82b3f5c7ed6} \\
4b15g\_3 & \texttt{317db08f25a69ec4} \\
4b15g\_4 & \texttt{31b7809526fde4ac} \\
4b15g\_5 & \texttt{35b1809726eda4cf} \\
oc5 & \texttt{60cf71524ad3b8e9} \\
oc6 & \texttt{902fb678e34d51ca} \\
oc7 & \texttt{6f95dc372a1b0e48} \\
oc8 & \texttt{b3927dfe814a0c65} \\
gyang & \texttt{253f4d6789abc1e0} \\
rd32 & \texttt{07694bad8fe1c325} \\
shift4 & \texttt{123456789abcdef0} \\
4bit-7-8 & \texttt{0123456879abcdef} \\
Alhagi01 & \texttt{2c8d096fabe45317} \\
Perk01 & \texttt{4f6d0ea9c5178b23} \\
\bottomrule
\end{tabular}\hspace{2em}%
\begin{tabular}{ll}
\toprule
function & $\pi(0)\pi(1)\cdots\pi(15)$ \\
\midrule
Perk02 & \texttt{032957a18bf4cd6e} \\
APP2.1 & \texttt{c7250feb63a1894d} \\
APP2.2 & \texttt{7e96b0d25fac1438} \\
APP2.3 & \texttt{af07e961dc53b842} \\
APP2.4 & \texttt{c9be678a2345fd01} \\
APP2.5 & \texttt{01f8459ebc763da2} \\
APP2.6 & \texttt{30167254b89efadc} \\
APP2.7 & \texttt{6b54201fe3c879da} \\
APP2.8 & \texttt{cf58321a7ed6b094} \\
APP2.9 & \texttt{016578f2edc3b49a} \\
APP2.10 & \texttt{0a2f894165e3cdb7} \\
APP2.11 & \texttt{89a247650fd3ce1b} \\
APP2.12 & \texttt{6f019274ba5c3ed8} \\
APP2.13 & \texttt{93abcd1708e2f456} \\
f1 & \texttt{0123fabd9c54e867} \\
f2 & \texttt{0123fabe874d695c} \\
g1 & \texttt{0123456789dcefba} \\
g2 & \texttt{012345678acefdb9} \\
g3 & \texttt{01234567b9fda8ec} \\
g4 & \texttt{0123d5f764b9eca8} \\
g5 & \texttt{0123c5e764a8b9fd} \\
g6 & \texttt{0123d5f764b9a8ec} \\
g7 & \texttt{01234d6feca8b975} \\
g8 & \texttt{0123e5d7649a8bcf} \\
g9 & \texttt{456781a320ecfdb9} \\
g10 & \texttt{01abc57fe438296d} \\
g11 & \texttt{0123c98fbe54da67} \\
g12 & \texttt{013a6b2f8e4d795c} \\
\bottomrule
\end{tabular}
\end{table}

%% file: tab_circuits.tex
\begin{table*}[!t]
\centering
\caption{Certified optimal circuits of the classical benchmarks and the further functions of \cite{Li2014}; gates applied from left to right; line~$1$ carries the most significant bit. $N(t)=\NOT(t)$, $C(c;t)=\CNOT(c;t)$, $T(ab;t)=\Toff_3(a,b;t)$, $T(abc;t)=\Toff_4(a,b,c;t)$, $P(ab;t)=\Per(a,b;t)$ and $P'(ab;t)=\Per^{-1}(a,b;t)$ (Section~\ref{sec:prelim:library}).}\label{tab:circuits}
\small
\begin{tabularx}{\textwidth}{lrr>{\raggedright\arraybackslash}X}
\toprule
function & QC & gates & circuit \\
\midrule
hwb4 & 19 & 10 & \texttt{C(3;4) C(4;2) C(2;1) C(1;3) P(32;4) P'(14;3) C(2;1) P'(13;4) C(4;2) C(3;1)} \\
4\_49 & 24 & 12 & \texttt{N(1) C(4;2) C(3;4) P'(21;3) P'(34;1) C(1;4) C(4;2) P'(12;3) P'(34;1) C(2;4) C(1;3) C(1;2)} \\
4\_49+hwb4 & 25 & 13 & \texttt{N(2) C(1;3) P(23;4) C(1;3) P'(43;1) P'(12;3) C(2;4) C(4;1) N(4) P'(43;2) C(2;3) C(1;3) C(3;4)} \\
dmasl & 23 & 8 & \texttt{P'(14;3) C(3;1) C(3;2) P'(12;4) P'(43;1) P'(41;2) P(12;3) C(4;3)} \\
mini\_alu & 16 & 4 & \texttt{P(23;4) P(41;2) P'(23;4) P'(41;2)} \\
nth\_prime4\_inc & 25 & 10 & \texttt{C(3;1) P(21;3) P'(34;2) C(1;4) C(3;1) P'(42;1) P(13;4) P(24;1) C(3;2) C(2;1)} \\
primes4 & 21 & 9 & \texttt{N(2) N(3) P'(12;3) P'(32;1) C(4;3) C(1;3) P'(23;4) C(4;3) P'(13;2)} \\
imark & 17 & 8 & \texttt{C(3;4) C(1;2) P'(21;4) C(4;1) P(31;2) P'(24;3) N(2) C(4;1)} \\
mperk & 13 & 7 & \texttt{P(12;3) N(2) P(24;1) C(3;4) C(1;4) C(4;3) C(3;2)} \\
mod10\_176 & 20 & 7 & \texttt{C(1;2) T(34;1) P(12;3) P(43;1) P'(12;3) N(4) C(1;2)} \\
decode42 & 28 & 10 & \texttt{C(2;4) P(14;3) C(2;3) C(3;2) P'(13;2) T(234;1) C(1;2) C(2;4) C(4;3) N(4)} \\
mod10\_171 & 32 & 8 & \texttt{P'(12;3) T(234;1) C(4;2) P(12;4) P(43;2) P(12;4) C(4;2) N(4)} \\
marab2011 & 27 & 12 & \texttt{N(2) P(23;4) C(4;3) C(2;1) P'(31;2) C(1;4) P(42;1) C(1;2) P'(23;4) P'(14;3) C(3;1) C(1;2)} \\
4b15g\_1 & 36 & 12 & \texttt{P'(12;3) T(134;2) C(1;4) N(3) C(2;1) C(3;2) P'(42;1) P'(13;4) P(24;1) C(3;2) C(4;3) C(1;4)} \\
4b15g\_2 & 27 & 12 & \texttt{C(3;2) C(4;1) C(2;3) P(12;4) P(34;2) C(2;4) P(41;3) P(32;4) C(1;2) P(24;3) C(4;1) N(4)} \\
4b15g\_3 & 27 & 12 & \texttt{P(13;2) P'(43;1) C(2;3) P'(12;4) P'(34;1) C(2;4) P'(41;3) N(4) C(3;2) C(4;3) C(2;4) C(1;3)} \\
4b15g\_4 & 34 & 13 & \texttt{C(2;3) C(1;2) N(4) P(32;1) T(124;3) P(14;2) C(4;3) P'(32;4) C(4;1) N(4) C(1;4) C(1;3) C(3;2)} \\
4b15g\_5 & 27 & 12 & \texttt{P'(23;1) P'(14;2) C(3;1) C(4;3) P(23;4) C(1;2) C(1;3) P'(42;1) P(31;4) N(4) C(4;3) C(1;2)} \\
oc5 & 32 & 11 & \texttt{C(1;4) C(3;2) N(4) C(4;3) P(12;3) P(34;2) C(1;4) P(24;1) C(3;4) T(134;2) C(4;2)} \\
oc6 & 34 & 10 & \texttt{N(4) T(234;1) P(21;4) C(1;3) C(4;1) P'(31;4) P(42;1) P(34;2) C(1;2) C(2;4)} \\
oc7 & 34 & 10 & \texttt{P'(34;2) C(2;4) C(1;2) P'(31;2) P(41;3) C(3;4) N(3) T(234;1) P'(21;3) C(3;2)} \\
oc8 & 34 & 10 & \texttt{P'(12;3) N(1) P'(43;1) C(1;4) P(32;1) C(1;3) T(134;2) P'(32;1) C(4;2) C(3;2)} \\
gyang & 35 & 11 & \texttt{N(1) C(1;2) C(1;3) T(134;2) P(24;1) P(13;4) P(24;3) P'(13;4) C(1;2) C(2;3) N(1)} \\
rd32 & 8 & 2 & \texttt{P(43;1) P(32;1)} \\
shift4 & 18 & 3 & \texttt{T(234;1) P(43;2) N(4)} \\
4bit-7-8 & 19 & 7 & \texttt{C(1;2) C(1;3) C(4;1) T(123;4) C(4;1) C(1;3) C(1;2)} \\
Alhagi01 & 21 & 9 & \texttt{C(2;3) P'(31;4) P'(42;1) P'(31;2) P(21;3) C(3;4) N(3) C(4;2) C(2;1)} \\
Perk01 & 26 & 7 & \texttt{C(4;3) T(23;1) N(2) C(4;2) T(123;4) P(41;3) C(4;2)} \\
Perk02 & 29 & 8 & \texttt{T(124;3) C(2;1) P(31;2) C(2;4) P'(43;1) P(21;4) C(3;1) C(2;3)} \\
\bottomrule
\end{tabularx}
\end{table*}

\begin{table*}[!t]
\centering
\caption{Certified optimal circuits of the test functions of earlier quantum-cost synthesis; notation as in Table~\ref{tab:circuits}.}\label{tab:circuits_lit}
\small
\begin{tabularx}{\textwidth}{lrr>{\raggedright\arraybackslash}X}
\toprule
function & QC & gates & circuit \\
\midrule
APP2.1 & 27 & 6 & \texttt{P(43;2) T(234;1) P'(41;3) N(2) C(3;2) P(21;3)} \\
APP2.2 & 35 & 10 & \texttt{C(4;3) N(2) T(123;4) N(1) C(4;1) P(13;2) P(41;3) T(23;1) P(41;3) N(4)} \\
APP2.3 & 22 & 10 & \texttt{P(42;1) N(3) C(3;2) C(3;1) C(1;3) P(12;4) C(3;1) P(43;2) P'(24;3) C(3;4)} \\
APP2.4 & 29 & 8 & \texttt{N(1) C(2;3) P(23;1) P(14;2) T(124;3) P'(13;4) C(3;2) N(3)} \\
APP2.5 & 23 & 8 & \texttt{C(3;4) C(1;2) P'(42;3) C(3;1) P'(14;2) P(13;4) P(42;1) P'(12;3)} \\
APP2.6 & 10 & 4 & \texttt{P'(42;3) P(43;2) N(4) C(4;3)} \\
APP2.7 & 20 & 8 & \texttt{P(42;3) C(1;4) P'(43;2) N(4) C(4;3) P(12;4) C(4;2) P'(34;1)} \\
APP2.8 & 34 & 10 & \texttt{P(41;2) C(2;3) N(2) C(2;1) P'(43;2) P(23;1) P'(41;2) T(123;4) C(4;3) N(4)} \\
APP2.9 & 29 & 11 & \texttt{C(2;4) P(31;2) N(4) C(4;3) P'(32;1) T(124;3) C(4;2) C(4;1) N(4) C(2;3) C(1;2)} \\
APP2.10 & 31 & 10 & \texttt{C(1;3) C(3;1) C(4;2) P'(21;3) C(4;1) P(13;2) C(4;3) P'(23;1) T(123;4) C(3;2)} \\
APP2.11 & 24 & 9 & \texttt{P'(42;3) P(31;4) N(1) C(4;3) P'(42;1) P(31;4) P'(42;1) C(4;2) C(2;1)} \\
APP2.12 & 28 & 6 & \texttt{N(3) P'(24;1) T(124;3) P'(12;4) C(3;2) T(24;1)} \\
APP2.13 & 35 & 8 & \texttt{C(3;4) P(21;3) T(134;2) N(1) P(23;4) P'(43;1) P'(21;4) P(14;3)} \\
f1 & 21 & 9 & \texttt{C(3;2) P(21;3) C(3;4) C(3;1) P'(14;2) C(1;3) P(32;4) P'(14;3) C(2;4)} \\
f2 & 23 & 11 & \texttt{C(2;3) C(3;4) C(4;1) P(41;3) P(32;4) P'(41;2) C(3;1) P(21;3) C(2;4) C(4;3) C(3;2)} \\
g1 & 10 & 4 & \texttt{C(2;4) P'(13;2) P(12;3) C(2;4)} \\
g2 & 12 & 6 & \texttt{C(4;2) P(12;4) C(3;2) P'(12;3) C(4;2) C(3;2)} \\
g3 & 12 & 6 & \texttt{C(4;2) P'(12;4) C(3;2) C(4;2) P'(12;3) C(3;2)} \\
g4 & 16 & 7 & \texttt{C(4;3) C(1;3) P(13;4) C(4;3) P(24;1) P(14;2) C(2;1)} \\
g5 & 18 & 6 & \texttt{P'(13;2) C(3;4) P'(14;3) P'(21;4) C(3;4) P'(24;1)} \\
g6 & 18 & 6 & \texttt{C(4;3) P'(13;4) P(14;2) C(4;3) P(24;1) P(21;4)} \\
g7 & 18 & 6 & \texttt{C(4;3) P(13;4) P'(42;1) P(41;2) C(4;3) P(12;4)} \\
g8 & 20 & 8 & \texttt{C(4;3) P'(13;4) P(14;2) P'(24;1) C(4;3) P'(13;4) C(2;4) C(2;3)} \\
g9 & 19 & 7 & \texttt{P'(13;2) C(3;4) P'(14;3) P'(21;4) C(3;4) P'(24;1) N(2)} \\
g10 & 21 & 9 & \texttt{C(4;3) P(13;4) C(4;3) P'(42;1) P(41;2) C(3;1) P(12;4) C(3;2) C(2;1)} \\
g11 & 22 & 10 & \texttt{C(2;3) P'(13;2) C(3;4) P'(24;1) P(13;4) P(24;3) C(3;4) C(1;2) C(2;3) C(2;1)} \\
g12 & 26 & 11 & \texttt{C(4;3) P'(13;4) P'(24;1) C(4;1) P(31;2) C(1;4) P(42;3) C(2;1) P'(13;2) C(3;2) C(2;4)} \\
\bottomrule
\end{tabularx}
\end{table*}